\documentclass[reprint,superscriptaddress,aps,prd,floatfix,nofootinbib,preprintnumbers,nobalancelastpage]{revtex4-2}
\usepackage{graphicx}
\usepackage[dvipsnames]{xcolor}
\usepackage{amsmath}
\usepackage{amsfonts}
\usepackage{amssymb}
\usepackage{bm}
\usepackage{slashed}
\usepackage{datetime}
\usepackage{hyperref}
\usepackage{orcidlink}
\usepackage{graphicx}
\usepackage[caption=false]{subfig}
\usepackage[utf8]{inputenc}

\hypersetup{colorlinks, urlcolor=BlueViolet, citecolor=Plum, linkcolor=PineGreen, linktocpage=true}

\begin{document}

\title{Fermionic Dark Matter Absorption: Supernova Bounds and the Geochemical Ceiling}

\author{Nicole F. Bell \orcidlink{0000-0002-5805-9828}}
\email{n.bell@unimelb.edu.au}
\author{Jayden L. Newstead \orcidlink{0000-0002-8704-3550}}
\email{jnewstead@unimelb.edu.au}
\author{Michael B. G. Verde \orcidlink{0009-0006-5570-4517}}
\email{michael.verde@student.unimelb.edu.au}
\affiliation{ARC Centre of Excellence for Dark Matter Particle Physics, \\
School of Physics, The University of Melbourne, Victoria 3010, Australia}

\begin{abstract}

Fermionic dark matter absorption on nucleons through the charged current operator permits processes which mimic neutrino-induced beta decay. These processes can result in the transmutation of long lived elements in detectors and ancient terrestrial minerals. However, the same operator permits the production of dark matter through electron capture in supernovae. In this work, we use supernova 1987A to derive stringent constraints on dimension-six charged current operators which couple nucleons, electrons, and a new dark fermion. These constraints are much stronger, and extend to much lower dark matter masses, when compared to existing bounds. We also propose a new detection method based on the geochemical detection of dark matter and provide sensitivity projections using the solar neutrino experiment LOREX. Together, the supernova constraints and LOREX projections provide sensitivity to a large region of previously inaccessible parameter space of light dark matter.   

\end{abstract}

\maketitle

\section{Introduction}
\label{sec:intro} 
The identity of dark matter (DM) stands as one of the greatest mysteries of our universe. Despite decades of increasingly sensitive experiments, the nature of dark matter remains elusive. This has spurred the theoretical development of increasingly creative detection channels. Conventional direct detection experiments search for halo DM through its elastic scattering off nuclear targets. Experiments of this type are sensitive to weak-scale DM, with masses in the range GeV--TeV. Exothermic inelastic DM scattering allows for much lower DM masses to be probed as the energy deposition is not limited by the DM kinetic energy~\cite{Graham:2010ca}. 

One possible form of inelastic scattering is DM absorption~\cite{Kile:2009nn, Dror:2019onn, Dror:2019dib}, in which an incoming DM particle is absorbed by a target, leaving only Standard Model (SM) particles in the final state. The momentum transfer of such a process is approximately set by the DM mass, allowing for sub-MeV masses to be probed. 

We consider the absorption of fermionic DM on nucleons through a charged current (CC) operator that allows the processes
 \begin{equation}
    \mathrm{DM} + N \leftrightarrow N' + e^{\pm} \, ,
    \label{Eq:Beta_nucleon_process}
\end{equation}
where $N$ and $N'$ denote different initial and final nucleons, respectively, and the sign of the electron, $e^{\pm}$, is fixed by charge conservation. We consider DM masses in the range $0.1$--$100~\rm{MeV}$, above which decay constraints are expected to become increasingly restrictive. The forward process, analogous to inverse beta decay, has been the primary focus of constraints on this interaction. The reverse process, by contrast, remains largely unexplored. However, because it mirrors neutrino production in core-collapse supernovae (SNe), it presents an opportunity to derive stringent constraints.

During core collapse, the hot and dense conditions of a proto-neutron star (PNS) provide an ideal environment for particle production. If the reverse process of Eq.~\eqref{Eq:Beta_nucleon_process} is possible, it opens a beyond-SM channel for PNS-cooling, potentially in conflict with observations. We estimate this cooling effect for SN1987A and use it to derive strong constraints on a general set of operators that permit CC DM absorption. For sufficiently large cross sections, however, dark states will be trapped within the PNS, rendering these constraints ineffective.

To probe the trapped region, we propose a novel terrestrial signature based on the nuclear version of the forward process of Eq.~\eqref{Eq:Beta_nucleon_process}:
\begin{equation}
    \mathrm{DM} + (A,Z) \rightarrow (A,Z \mp 1)^{(*)} + e^{\pm} \, .
    \label{Eq:Beta_process}
\end{equation}
These nuclear transitions can be probed by tagging the final-state electron, the nuclear recoil and/or the nuclear de-excitation in a detector~\cite{Dror:2019dib, Dror:2019onn}. One such analysis, tagging only the electron, was performed by the EXO collaboration~\cite{EXO-200:2022adi}. Alternatively, the appearance of transmuted elements inside a detector can be detected using radiochemical techniques. This approach has been demonstrated in solar-neutrino capture experiments, first with chlorine at Homestake~\cite{Cleveland:1998nv}, and subsequently with gallium at SAGE~\cite{SAGE:2009eeu}, GALLEX~\cite{GALLEX:1998kcz}, and GNO~\cite{GNO:2005bds}. These experimental results can be recast to constrain the DM contribution to the transmutation signal~\cite{Ishidoshiro:2026xga}.

Regardless of the detection method, the incoming DM must have sufficient energy to induce a nuclear transition. This sets the minimum DM mass accessible to a given experiment. The solar neutrino experiment LOREX aims to determine the solar $pp$ neutrino flux by utilising a nuclear transition with one of the lowest energy thresholds~\cite{PAVICEVIC1988287, Pavicevic:2001wpz, E121:2024zpp}. In Sec.~\ref{Sec:Geochem}, we project the first \textit{geochemical} sensitivity to DM-induced beta decay using LOREX. Together, our SN constraints and LOREX projections provide complementary sensitivity across a dark matter mass range of approximately $0.1 - 100 ~\rm{MeV}$.

Our work illustrates a broader class of phenomena in which a dark state replaces a neutrino in a SM process. This allows neutrino experiments to serve as powerful probes of the analogous DM interaction. For example, DM-induced \textit{nucleon} decay has been studied in neutrino detectors such as Super-Kamiokande~\cite{Huang:2013xfa, Berger:2023ccd, Bell:2025uup}. Another such example is the decay of mesons to dark states~\cite{Bird:2004ts, Kamenik:2011vy, Fabbrichesi:2019bmo, NA62:2020pwi, Dutta:2023fij}.

The outline of this paper is as follows:  In Section~\ref{Sec:CC_Op}, we present the CC operator and its possible constructions. In Section~\ref{Sec:SN_Const}, we derive robust SN constraints on the CC operators. In Section~\ref{Sec:Geochem}, we present the projected sensitivities of the neutrino experiment LOREX and establish a complementary \textit{geochemical ceiling}. We conclude in Section~\ref{Sec:Conclusion}.

\section{Operators for Charged Current Fermionic Absorption}
\label{Sec:CC_Op}
The most general lowest-dimensional operators that allow the CC process of Eq.~\eqref{Eq:Beta_nucleon_process} are of the form:
\begin{equation}
    \mathcal{L} = \frac{g_i^{H} g_i^{D}}{\Lambda^2} \big[\bar{p} \Gamma_{i} n\big] \big[\bar{e} \Gamma'_{i} \chi \big] + h.c \, ,
    \label{Eq:Gen_op}
\end{equation}
where $\chi$ represents a new dark fermion, and $p$, $n$ and $e$ denote the SM proton, neutron and electron, respectively. We explicitly split the interaction strength into the couplings $g_i^{H}$ and $g_i^D$, associated with the hadronic and dark currents, respectively. The energy scale is set by $\Lambda$. The interaction is a dimension-six four-fermion operator, with Lorentz structures $\Gamma_i$ and $\Gamma'_i$ for the two bilinears. Neglecting the tensor bilinears, there are a total of eight independent operators that can be constructed. Using a chiral basis for the DM-lepton bilinears, these can be expressed as 
\begin{gather}
    \mathcal{O}_{S}^R = \big[\bar{p} n\big] \big[\bar{e} P_R \chi \big] \, , \label{Eq:Scalar_R_Op}\\
    \mathcal{O}_{P}^R =\big[\bar{p} \gamma^5 n\big] \big[\bar{e} P_R \chi \big] \, , \\
    \mathcal{O}_{V}^R = \big[\bar{p} \gamma_{\mu} n\big] \big[\bar{e} \gamma^{\mu} P_R \chi \big] \, ,\\
    \mathcal{O}_{A}^R = \big[\bar{p} \gamma_{\mu} \gamma^{5} n \big] \big[\bar{e} \gamma^{\mu} P_R \chi \big]\, , \label{Eq:Axial_R_Op} 
\end{gather}
where $P_R$ denotes the right-handed projection operator, and the remaining four operators are obtained by replacing $P_R$ with $P_L$. 

To match the chiral structure of the SM, we focus on the case where the underlying quark-level operator has a pure $V-A$ structure.  At the hadronic level, this gives rise to vector and axial-vector contributions, which can be written as
\begin{equation}
    \mathcal{L}_{V-A} = \left(\frac{g_{V}^{H} g_{V}^{D_R}}{\Lambda^2} \mathcal{O}_{V}^R - \frac{g_{A}^{H} g_{V}^{D_R}}{\Lambda^2} \mathcal{O}_{A}^R \right) + h.c\, .
\end{equation}
This choice is widely adopted~\cite{Dror:2019onn, Ishidoshiro:2026xga,EXO-200:2022adi}. To facilitate comparison with previous results, we write the interaction in the form
\begin{equation}
    \mathcal{L}_{V-A} = \frac{1}{\Lambda_{\rm eff}^2} [\bar{p} \gamma_{\mu}(1 - \lambda \gamma^5)n][\bar{e} \gamma^{\mu} P_R \chi] + h.c \, ,
    \label{Eq:Beta_op}
\end{equation}
where the ratio of the hadronic couplings is $\lambda \equiv g_{A}^H / g_{V}^H$ and $\Lambda_{\rm eff} \equiv \Lambda / \left(g_{V}^H g_{V}^{D_R}\right)^{1/2}$. Because the underlying quark-level current is identical to that in SM beta decay, the hadronic-level structure must also mirror the SM, for which $\lambda = 1.2694$~\cite{Formaggio:2012cpf}. Our results for the full set of operators can be found in Appendix~\ref{Sec:Appendix_chiral}.

Collider searches can in principle place bounds on the quark-level operators, which could then be translated to the nucleon-level. However, these constraints are dependent on the ultraviolet (UV) completion of the operator (see Ref.~\cite{Dror:2019dib} for a UV completion of Eq.~\eqref{Eq:Beta_op} involving a heavy $W_R$ mediator). Here we remain model agnostic, and therefore do not consider constraints on possible UV completions.

For $m_{\chi} >  2 m_e$, the operator in Eq.~\eqref{Eq:Beta_op} can also induce the three-body decay $\chi \rightarrow e^+ e^- \nu$. Since any operator containing $\bar{p}\gamma_\mu(1-\lambda\gamma^5)n$ must match onto $\bar{u}\gamma_\mu(1-\gamma^5)d$, this decay can proceed through a virtual pion. We estimate the decay rate using the results of Ref.~\cite{Dror:2019dib} and derive a constraint from indirect-detection searches for the decay products based on Ref.~\cite{Essig:2013goa}. The resulting constraint is shown by the grey region in Fig.~\ref{fig:Main_plot}. Note that $\chi$ may have additional decay channels depending on the UV completion.

\section{Supernova Constraints}
\label{Sec:SN_Const}
Core-collapse SNe provide an extremely dense environment, with temperatures reaching $\sim50$ MeV~\cite{Sumiyoshi:2005ri}. Under these conditions, protons capture electrons, producing neutrinos. Indeed, neutrino production and transport are central to the energy evolution of the PNS. Outside the dense core, neutrinos can escape, carrying away most of the energy released during collapse, and cooling the PNS. It has long been recognised that additional weakly-coupled beyond-SM particles could modify supernova dynamics~\cite{FALK1978511} or cause anomalous cooling of neutron stars~\cite{PhysRevLett.53.1198}. 

Following observations of the neutrino burst duration of SN1987A~\cite{Kamiokande-II:1987idp}, a quantitative bound on additional energy-loss channels was established, now known as the Raffelt criterion~\cite{Raffelt:1996wa}. The most basic form of this criterion requires that any exotic particle produced during a SN cannot cool the PNS faster than neutrino emission, i.e.
\begin{equation}
    L_{\chi} < L_{\rm Raffelt} = 3 \times 10^{52}~\rm erg/s \, ,
    \label{Eq:Raffelt_crit}
\end{equation} 
where $L_{\chi}$ is the luminosity of the dark state $\chi$. 

Supernova cooling has recently been used to constrain fermionic dark matter absorption through neutral-current neutrino-devouring operators~\cite{Lin:2025mez} and through effective couplings to electrons~\cite{Manzari:2025jbc}. Here we consider the charged-current nucleon operator, where $\chi$ is produced by electron capture on protons:
\begin{equation}
    e^- + p \rightarrow  \chi + n\, .
    \label{Eq:Electron_cap_eq}
\end{equation}
This process is analogous to the production of neutrinos through electron capture. We assume that this process occurs exclusively within the PNS. This assumption conservatively underestimates the luminosity of $\chi$, since some production is expected to occur outside the core of the SN. We take the PNS to have a radius of $R_{\rm core } = 10 ~\rm km$ and a volume of $V_{C}=4 \pi R_{\rm core }^3 / 3$. 

Throughout the PNS core we assume constant number densities of neutrons ($n_n$), protons ($n_p$), and electrons ($n_e$). We adopt $n_n \approx 10^{38} ~\rm cm^{-3}$ and $n_e \approx n_p \approx 0.1 n_n$, which are consistent with SN simulations~\cite{Hudepohl:2009tyy, Lin:2025mez}.

To constrain the process in Eq.~\eqref{Eq:Electron_cap_eq}, there are two regimes to consider:
\begin{enumerate}
    \item \textit{Free streaming}: $\chi$ is produced within the core of the SN and escapes without further interaction.
    \item \textit{Trapping}: For sufficiently large interaction cross sections, $\chi$ will undergo secondary interactions and become trapped in the SN.
\end{enumerate}

\subsection{Free Streaming Regime}
\label{Sec:Free_Streaming}
In the free streaming regime $\chi$ particles are produced throughout the core of the PNS and are assumed to escape without any secondary interactions. The $\chi$ luminosity is then obtained by integrating over both the energy distribution of the incoming electrons, $E_{e}$, and the outgoing $\chi$ energy, $E_{\chi}$:
\begin{align}
    L_{\chi} = V_{C} n_e n_p &\int_{E_e^{\rm min}}^{\infty} dE_e ~P_e(E_e) v_e(E_e) \notag \label{Eq:DM_Lum_FS} 
    \\ &\times \int_{E_{\chi}^-}^{E_{\chi}^+} d E_{\chi} E_{\chi} \frac{d \sigma}{d E_{\chi}} \big[1 - f(E_n)\big] \, , 
\end{align} 
where $v_e$ is the electron velocity, given by
\begin{equation}
    v_e (E_e) = \frac{\sqrt{E_e^2 - m_e^2}}{E_e} \, .
\end{equation}
The electron energy spectrum is described by a Fermi-Dirac distribution, with the normalised probability density function
\begin{equation}
    P_e(E) = \frac{E^2 f(E)}{\displaystyle \int_{m_e}^{\infty} dE~E^2 f(E)} \, ,
\end{equation}
where 
\begin{equation}
    f(E) = \frac{1}{e^{(E - \mu)/T}+1} \, .
\end{equation}
We take the average PNS core temperature to be $T_{\rm core} = 30 ~\rm MeV$, such that the electrons can be considered ultra-relativistic. As such, their density of states scales as $g(E) \propto E^2$. For the adopted value of $n_e$, a consistent choice of $\mu_e \approx 109 ~\rm MeV$ is made. The lower limit for the integration over $E_e$ is the minimum energy required for the incoming electron to induce the reaction, given by
\begin{equation}
    E_e^{\rm min} = \frac{(m_n +m_{\chi})^2 - m_p^2 - m_e^2}{2m_p}.
\end{equation}

The integration limits for the energy of the outgoing $\chi$ are obtained from boosting from the centre of mass frame (CoM) to the lab frame, defined to be the frame in which the initial proton is at rest. In general, assuming a process of the form $1 + 2 \rightarrow 3 + 4$, where particle $2$ is at rest in the lab frame, the range of energies for particle $3$ is
\begin{equation}
    E_3^{\pm} = \gamma \left( E_3^{\rm CoM} \pm \beta \sqrt{(E_3^{\rm CoM})^2 - m_3^2} \right) \, ,
    \label{Eq:Integ_bounds}
\end{equation}
where the CoM energy of particle 3 is
\begin{equation}
    E_3^{\rm CoM} = \frac{s + m_3^2 - m_4^2}{2\sqrt{s}} \, ,
\end{equation}
and
\begin{equation}
    s = m_1^2 + 2m_2 E_{1} + m_{2}^2 \, . 
\end{equation}
The boost to the lab frame can then be performed using 
\begin{align}
    \gamma = \frac{E_{1} + m_2}{\sqrt{s}}~~\mathrm{and}~~ \beta=\frac{\sqrt{E_{1}^2 - m_{1}^2}} {E_{1} + m_2} \, .
    \label{Eq:Boost}
\end{align}

The final term in the square brackets of Eq.~\eqref{Eq:DM_Lum_FS} accounts for Pauli blocking of the final state neutron. Note that $E_n \approx E_e + m_p - E_{\chi}$ and a value of $\mu_n \approx 0.957 ~\rm GeV$ is assumed, which is consistent with the chosen PNS core temperature and neutron number density.

\begin{figure*}[t]
    \centering
    \includegraphics[width=0.8\linewidth]{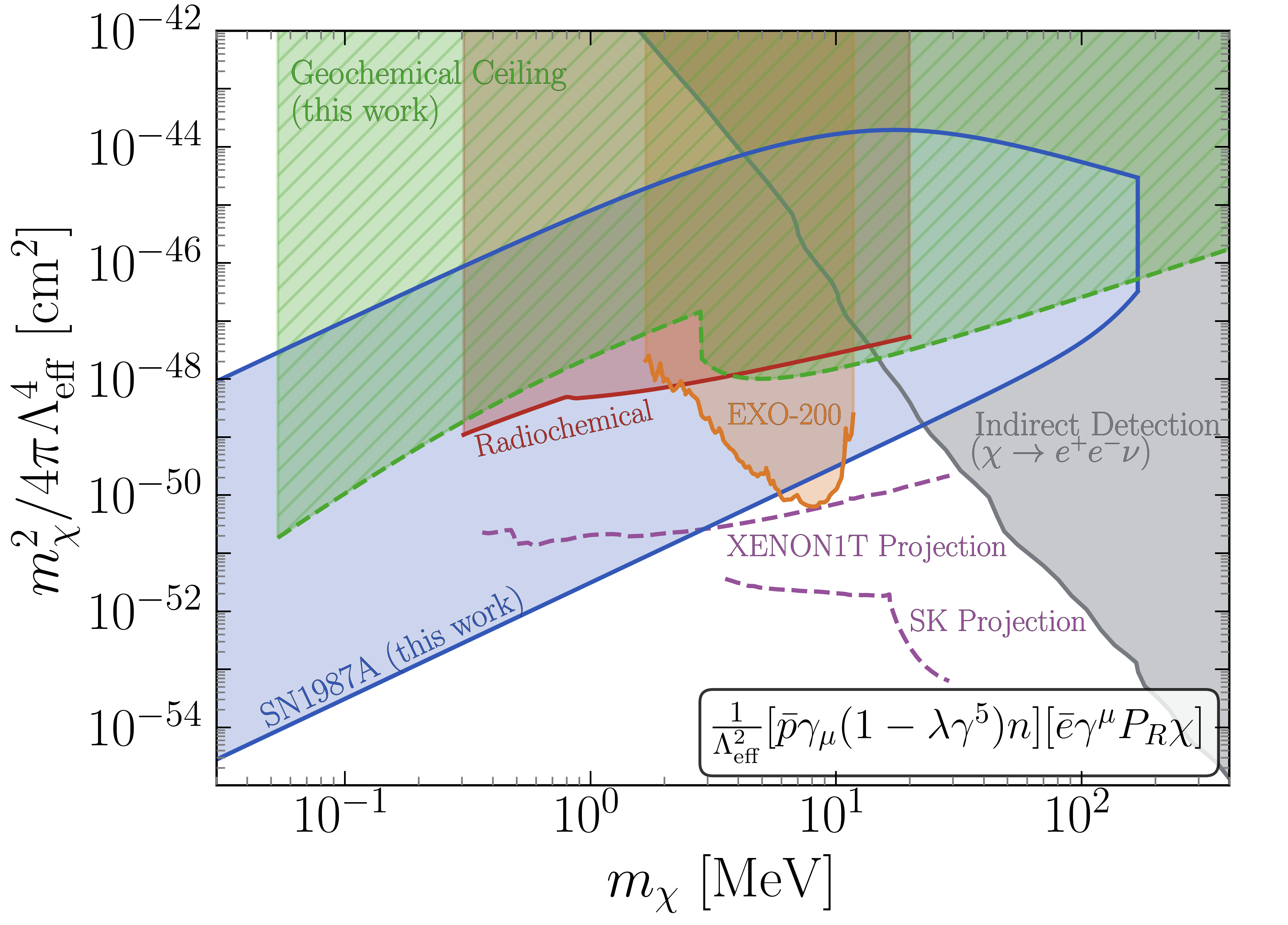}
    \caption{Bounds on the dimension-six operator presented in Eq.~\eqref{Eq:Beta_op}. Dashed lines denote experimental projections whereas solid lines show excluded regions. The green and blue shaded regions show the geochemical projection and supernova bound derived in this work, respectively.}
    \label{fig:Main_plot}
\end{figure*}

Neglecting the electron mass, as $E_e \gg m_e$, the electron-capture differential cross section is
\begin{equation}
    \frac{d \sigma}{d E_{\chi}} = \left( \frac{1}{8 \pi E_e} \right) \left( \frac{1}{4 m_p E_e} \right) |M|^2 \, ,
\end{equation}
where the squared matrix element is 
\begin{align}
    |M|^2 = \frac{4}{\Lambda_{\rm eff}^4} \Big[ (&\lambda^2 -1 ) m_n m_p(p_{\chi} \cdot p_e) \Big. \notag \\ &\left. + (\lambda - 1)^2 (p_{\chi} \cdot p_p)(p_e \cdot p_n) \right. \notag \\  &\Big.+ (\lambda +1)^2 (p_{\chi} \cdot p_n)(p_e \cdot p_p) \Big] \, .
    \label{Eq:Matrix_Element}
\end{align}
For ease of comparison with existing constraints, we shall express the bound on the CC operator in terms of the parameter $m_{\chi}^2 / 4 \pi \Lambda_{\rm eff}^4$, which has the dimensions of a cross section. The free streaming SN bound is obtained by imposing the Raffelt criterion in Eq.~\eqref{Eq:Raffelt_crit} on the luminosity in Eq.~\eqref{Eq:DM_Lum_FS}. This sets the lower boundary of the blue shaded region in Fig.~\ref{fig:Main_plot}.

\subsection{Trapping Regime}
\label{Sec:Trapping}

For sufficiently large interaction cross sections, $\chi$ can become trapped in the core via the inverse process of Eq.~\eqref{Eq:Electron_cap_eq},
\begin{equation}
    \chi + n \rightarrow p + e^- \, .
    \label{Eq:Dm_absorb}
\end{equation}
These absorbed $\chi$ particles do not contribute to the luminosity, $L_{\chi}$. This will result in an upper cutoff on the free streaming bound derived in the previous section. 

The trapping region will occur when the PNS becomes optically thick to $\chi$ absorption. We will define the decoupling radius, $R_{\rm dec}$, by requiring that the optical depth from $R_{\rm dec}$ to the exterior is equal to 2/3,
\begin{equation}
    \tau (R_{\rm dec}) = \int_{R_{\rm dec}}^{\infty} dr ~n_n(r) \sigma(T(r)) = \frac{2}{3} \, .
    \label{Eq:Optical_Depth}
\end{equation}
In the strongly trapped regime, we expect $\chi$ to reach thermal equilibrium with the surrounding medium through the interplay of production via electron capture, $e^-+p\rightarrow\chi+n$, and absorption via the inverse process, $\chi+n\rightarrow p+e^-$. The resulting thermalised $\chi$ population will form a sphere of radius $R_{\rm dec}$, which radiates approximately as a blackbody. This decoupling radius defines the last absorption surface for the $\chi$ particles, beyond which they can freely escape.

The radius-dependent temperature and neutron number density profiles are adopted from Ref.~\cite{Gupta:2025ygk}, where
\begin{equation}
    T(r) = \begin{cases}
    T_{\rm core} &  r \leq R_{\rm core} \\
    T_{\rm core}\left(\frac{r}{R_{\rm core}}\right)^{-5/3} &  r > R_{\rm core}
\end{cases} \, ,
\end{equation}
and
\begin{equation}
    n_n(r) = \begin{cases}
    n_n &  r \leq R_{\rm core} \\
    n_n\left(\frac{r}{R_{\rm core}}\right)^{-5} &  r > R_{ \rm core}
\end{cases} \, ,
\end{equation}
where we use the same values quoted in Sec.~\ref{Sec:SN_Const}.

The total cross section for the trapping process is given by
\begin{equation}
    \sigma(E_{\chi}) = \frac{1}{32 \pi m_n (E_{\chi}^2 - m_{\chi}^2)} \int_{E_p^-}^{E_p^+} dE_{p} ~|M|^2 \, ,
    \label{Eq:Trapping_Cross_section}
\end{equation}
where the form of the squared matrix element is identical to Eq.~\eqref{Eq:Matrix_Element} but now with the incoming neutron considered stationary. The integration limits are determined by Eqs.~\eqref{Eq:Integ_bounds}--\eqref{Eq:Boost} with the initial state neutron now taken to be at rest.

The temperature dependence in Eq.~\eqref{Eq:Trapping_Cross_section} arises through the energy of the incoming $\chi$ particle, which is taken to be 
\begin{align}
    E_{\chi}(T) &= \langle E_{\chi}(T) \rangle = \frac{\langle u_{\chi}(T) \rangle}{ \langle n_{\chi}(T) \rangle}  \nonumber \\ &=\frac{\displaystyle \int_0^{\infty} dp_{\chi}~p_{\chi}^2 E_{\chi} \left(e^{\left(E_{\chi} - \mu_{\chi}\right)/T}+1\right)^{-1}}{\displaystyle \int_0^{\infty} dp_{\chi}~p_{\chi}^2 \left(e^{\left(E_{\chi} - \mu_{\chi}\right)/T}+1\right)^{-1}} \, ,
\end{align}
where $E_{\chi} = \sqrt{p_{\chi}^2 + m_{\chi}^2}$, and $u_{\chi}$ and $n_{\chi}$ denote the energy density and number density of $\chi$, respectively. The temperature is set to be the value at $R_{\rm dec}$. We assume $\chi$ is in chemical equilibrium inside the core, which gives it a chemical potential of $\mu_{\chi} \approx 0.028~\rm{GeV}$. As for the other species, the chemical potential is expected to fall rapidly outside of the core. However, we will use the larger core value of $\mu_{\chi}$ at $R_{dec}$. This choice conservatively overestimates the trapping cross section, lowering the trapping bound and reducing the excluded region.

The trapping region of radius $R_{\rm dec}$ radiates like a blackbody and thus has a luminosity given by
\begin{equation}
    L_{\chi} = 4 \pi R_{\rm{dec}}^2 \sigma_B T_{\rm{dec}}^4 \exp \left( -\frac{m_{\chi}}{T_{\rm{dec}}} \right) \, , 
    \label{Eq:L_DM_BB}
\end{equation}
where $T_{\rm dec} = T(R_{\rm dec})$ and $\sigma_B = (7/8) \times 2 \times \pi^2 / 120$ is the Stefan-Boltzmann constant for a fermion. The exponential factor takes into account the Boltzmann suppression that will become dominant when $m_{\chi} > T_{\rm dec}$.

We determine the largest cross section for which SN cooling can occur by requiring that the luminosity of the thermalised $\chi$ sphere is less than the Raffelt value. Accordingly, the decoupling radius, $R_{\rm dec}$, is taken to be the largest radius which satisfies $L_{\chi} = L_{\rm Raffelt} = 3 \times 10^{52} ~\rm erg/s$. This radius is dependent upon the mass of $\chi$ due to the Boltzmann suppression factor in Eq.~\eqref{Eq:L_DM_BB}. 

Performing the optical depth integral and enforcing the restriction in Eq.~\eqref{Eq:Optical_Depth} yields the trapping limit on the parameter $m_{\chi}^2 / 4 \pi \Lambda_{\rm eff}^4$. This is shown by the upper cutoff of the blue shaded region in Fig.~\ref{fig:Main_plot} for the standard $V-A$ operator, with the remaining operator bounds given in Appendices~\ref{Sec:Appendix_chiral} and \ref{Sec:Appendix_lorentz}. 

\subsection{Discussion}

Our SN1987A bound (blue shaded exclusion region) is much stronger than existing experimental constraints (solid red and orange curves) across almost the entire mass range shown in Fig.~\ref{fig:Main_plot}. It also remains stronger than future projections (dashed curves) for $m_\chi < 3~\rm{MeV}$. The constraint scales as $m_\chi^2$, reaching very small cross sections at low $\chi$ masses. This corresponds to an approximately constant constraint on the energy scale, $\Lambda_{\rm eff}^{\rm free} \approx 17.8~\rm{TeV}$ and $\Lambda_{\rm eff}^{\rm trap} \approx 418~\rm{GeV}$ for free-streaming and trapping, respectively. 

For comparison, the potential reach of dedicated searches for DM induced beta decay at XENON1T and Super-Kamiokande (purple dashed curves) are shown from Ref.~\cite{Dror:2019dib}. These curves assume idealised searches, whereas real analyses, such as the one by EXO-200 \cite{EXO-200:2022adi} (solid orange curve), yield much more modest sensitivities. The radiochemical bound (red curve) was taken from Ref.~\cite{Ishidoshiro:2026xga}. This bound was obtained by recasting solar neutrino measurements from Homestake, SAGE, GALLEX and GNO to constrain the production of transmuted elements due to DM.

The sharp cutoff of our SN1987A bound at $m_\chi \sim 200 $ MeV is due to the inefficient production of heavier DM particles, which causes the $\chi$ luminosity to fall below the Raffelt value. Therefore, no bound can be set beyond this point. The rounding off of the upper trapping limit is due to the Boltzmann suppression in the luminosity, which becomes important for $m_{\chi} > T_{\rm core} = 30 ~\rm MeV$.

Note that our SN1987A constraint has the important feature that it does not require $\chi$ to be a DM candidate. Therefore, it applies to any new light particle which permits CC absorption through the considered operators. In this sense it is more general than the existing constraints and projections, which rely on a flux of ambient DM. Consequently, our SN1987A result is the only probe which applies within the region where the $\chi$'s lifetime is ruled out due to indirect detection constraints.

The existing constraints and projections have upper cutoffs (at larger DM mass) that reflect the limited analysis windows of their respective sources. We note that, in principle, these curves should extend to higher masses. However, except for the Super-K projection, these curves already extend into the region ruled out by indirect detection. 

All of the existing constraints and projections suffer from a kinematic restriction at low DM mass: the incoming DM particle must have sufficient energy to overcome the energy threshold of the relevant nuclear transition. Our SN1987A bound does not suffer from this restriction, allowing smaller $\chi$ masses to be probed. However, at larger interaction strengths, where the $\chi$ particles become trapped in the PNS, there remains a window of unconstrained parameter space below $m_\chi \sim 0.3~\rm{MeV}$. The geochemical detection method discussed in the next section can probe this window.

\section{Dark Matter Induced Beta Decay: A Geochemical Ceiling}
\label{Sec:Geochem}

Motivated by the desire for a model-independent constraint on lighter DM in the stronger-coupling (trapped) region, we now propose a new detection method: the \textit{geochemical} detection of DM. This is analogous to the radiochemical detection method, except that the target mass consists of ancient terrestrial mineral samples and the exposure times are measured in millions of years. Much like in proposed paleo-detectors~\cite{Baum:2018tfw,Drukier:2018pdy}, integration over geological timescales probes the time-averaged dark matter flux, mitigating the risk that the Solar System currently resides in a local dark matter underdensity~\cite{Baum:2021chx}. To estimate the sensitivity of this method, we will build on the proposal for the geochemical detection of solar neutrinos.

In 1976, Freedman identified the nuclear transition of thallium-205 ($^{205}$Tl) to lead-205 ($^{205}$Pb) as having a remarkably small energy threshold, thereby making it suitable for solar neutrino observation~\cite{Freedman:1976exx}. This motivated the development of the LORandite EXperiment (LOREX), first proposed in 1988~\cite{PAVICEVIC1988287}. The goal of LOREX is to measure the $pp$ solar neutrino flux using ancient terrestrial samples of lorandite ($\rm TlAsS_2$)~\cite{Pavicevic:2001wpz}. As $^{205}$Tl is naturally stable, any excess of $^{205}$Pb above the expected background would provide evidence for neutrino-induced beta decay. Because these ore samples are millions of years old, such a measurement would provide a long-term time-averaged determination of the neutrino flux, a unique measurement that cannot be obtained through other methods. 

We will now reinterpret this process from a DM perspective to obtain a projected geochemical constraint on CC DM absorption. The nuclear interaction of interest is 
\begin{equation}
    \chi +{}^{205}_{~\,81}\rm{Tl} \rightarrow {}^{205}_{~\,82}\rm{Pb} + e^- \, ,
    \label{Eq:Thallium_decay}
\end{equation}
which has an energy threshold of approximately $50.6~\rm keV$~\cite{E121:2024zpp}. This allows us to consider smaller DM masses than those for the existing bounds in Fig.~\ref{fig:Main_plot}.

The evolution of the number of $^{205}$Pb atoms in a sample of lorandite, $N_{Pb}$, can be written as
\begin{equation}
    \frac{dN_{Pb}}{dt} = n_{DM}\langle \sigma v \rangle N_{Tl} - \lambda_{Pb} N_{Pb}(t) \, ,
    \label{Eq:Pb_Rate}
\end{equation}
where the first term describes the production of $^{205}$Pb through DM-induced beta decay, while the second describes its loss through radioactive decay. The decay constant of $^{205}$Pb, $\lambda_{Pb} = 4.01\times10^{-8}~\rm yr^{-1}$, and the number of $^{205}$Tl atoms in a $405.5\rm{g}$ lorandite sample, $N_{Tl} = 5.069 \times 10^{23}$, are taken from Ref.~\cite{E121:2024zpp}. The DM interaction rate is proportional to the velocity-averaged cross section, $\langle \sigma v \rangle$, and the DM number density, $n_{DM} = 0.3 \rm{~GeVcm^{-3}} / m_{\chi}$. Equation~\eqref{Eq:Pb_Rate} can be solved to find
\begin{equation}
    \langle \sigma v \rangle = \left(\frac{\lambda_{Pb}N_{Pb}}{N_{Tl}} \right) \left(\frac{1}{n_{DM}}\right) \left( \frac{1}{1 - e^{-\lambda_{Pb} t_{s}}}\right) \, ,
\end{equation}
where the age of the lorandite sample is denoted by $t_s$. 

For a lorandite sample of age $t_s = 4.31~\rm Myr$, LOREX expects to observe approximately $5677$ atoms of $^{205}$Pb due to solar neutrinos~\cite{E121:2024zpp}. To explore the sensitivity of LOREX to DM, we assume that this entire $^{205}$Pb yield is instead due to DM-induced beta decay.
Using these values, we project an approximate upper bound on the thermally averaged cross section
\begin{equation}
    \langle \sigma v \rangle \leq 2.99 \times 10^{-37} ~\rm{cm^3 s^{-1}} \times \left( \frac{m_{\chi}}{1~\rm{ MeV}}\right) \, . 
    \label{Eq:Geochem_ceiling_bound}
\end{equation}

In deriving this projection, we have not used the operator defined in Eq.~\eqref{Eq:Beta_op}, but have only assumed that a process of the form shown in Eq.~\eqref{Eq:Beta_process} occurs. More generally, this result applies to any DM interaction that converts $^{205}$Tl into $^{205}$Pb, irrespective of the nature of $\chi$ or the presence of any additional final-state products. It therefore serves as a general geochemical ceiling on the cross sections for DM-induced beta decay-like processes.

\subsection{The Charged Current Operators}
This methodology can now be applied to the specific operator of Eq.~\eqref{Eq:Beta_op}. Note that DM-induced beta decay is identical to the trapping mechanism discussed in Sec.~\ref{Sec:Trapping}. We can therefore reuse the squared matrix element and cross section expressions presented in Eqs.~\eqref{Eq:Matrix_Element} and~\eqref{Eq:Trapping_Cross_section}. However, as we are now considering galactic velocities, we will approximate $E_{\chi} \approx m_{\chi}$. This simplifies the cross section expression to 
\begin{equation}
    \langle \sigma v\rangle_i = \frac{|\vec{p}_e|_i}{16\pi m_{\chi} M^2_{Tl}} |M|_i^2 \, ,
    \label{Eq:Beta_cross_section}
\end{equation}
with the squared matrix element now given by
\begin{align}
    |M|_i^2 = &\frac{4 M_{Tl} m_{\chi}}{\Lambda_{\rm eff}^4} \mathcal{F}(Z+1, E_e^i) \nonumber \\
    \times &\Bigl[E_e^i(2M_{Tl} - M^i_{Pb} + 2m_{\chi} - E_e^i) - m_e^2\Bigr. \nonumber \\
    +&2\lambda \left((E_e^i)^2 - m_e^2\right) \nonumber \\
    +&\Bigl. \lambda^2(E_e^i(2M_{Tl} + M^i_{Pb} + 2 m_{\chi} - E_e^i) - m_e^2) \Bigr] \, . 
    \label{Eq:Thallium_Matrix_Element}
\end{align}
The terms in the square brackets correspond to the vector, interference, and axial vector contributions, respectively. As the beta decay process is embedded within a nucleus, we approximate the nuclear matrix element by substituting
\begin{align}
    m_n \rightarrow M_{Tl}, ~~~m_p \rightarrow M_{Pb}\, ,
\end{align}
where $M_{Tl}$ and $M_{Pb}$ are the masses of the $^{205}$Tl and $^{205}$Pb nuclei, respectively. We also include the Fermi function, $\mathcal{F}(Z+1, E_e)$, to account for Coulomb interactions. The forms of Eqs.~\eqref{Eq:Beta_cross_section} and~\eqref{Eq:Thallium_Matrix_Element} are consistent with Ref.~\cite{Dror:2019dib}, from which the expression for the Fermi function is obtained. 

The momentum of the outgoing electron, $|\vec{p}_e|_i = \sqrt{(E_e^i)^2-m_e^2}$, is determined by
\begin{equation}
    E_e^i = \frac{(M_{Tl} + m_{\chi})^2 + m_e^2 - (M_{Pb}^i)^2}{2(M_{Tl} + m_{\chi})} \, .
\end{equation}
The $i$ index labels a particular excited state of $^{205}$Pb. The total thermally averaged cross section is obtained by taking the incoherent sum over all kinematically accessible nuclear transitions, 
\begin{equation}
    \langle \sigma v \rangle = \sum_i \langle \sigma v \rangle_i \, .
\end{equation}

The ground states of $^{205}$Tl and $^{205}$Pb have spin-parity assignments of $J^{\pi} = 1/2^+$ and $J^{\pi} = 5/2^-$, respectively. Due to $\Delta J = +2$ and the change in parity, the ground-state to ground-state transition is strongly suppressed and is classified as a ``first-forbidden" transition\footnote{A transition with $\Delta J=0,\pm 1,\pm 2$ and a change in parity.}. The lowest-energy allowed transition has a threshold of approximately $2.8~\rm MeV$ and a spin-parity of $J^{\pi} = 1/2^+$. This is a Gamow-Teller transition and, as such, the axial-vector term in the squared matrix element will dominate above this threshold. Below this threshold, a first-forbidden transition with a threshold of approximately $52.9~\rm keV$ has been shown to dominate the cross section~\cite{E121:2024zpp}. Thus, we expect that DM absorption will proceed via the allowed transition down to $m_\chi \sim 2.8~\rm{MeV}$, and be suppressed, but still permitted, down to $m_\chi\sim 53~\rm{keV}$. 

As a first estimate of this process, we approximate the total cross section by including only the low-threshold first-forbidden transition and the lowest allowed transition,
\begin{equation}
    \langle \sigma v \rangle = C_k \langle \sigma v \rangle_{52.9~\rm keV} + \langle \sigma v \rangle_{2.8~\rm MeV} \, ,
\end{equation}
where $C_k = 7.6 \times 10^{-3}$ is the nuclear shape factor that accounts for the suppression of the forbidden transition~\cite{Leckenby:2024pmj}. This nuclear shape factor depends on the energy of the incoming DM particle. However, as shown in Ref.~\cite{E121:2024zpp}, this factor is approximately constant at low energies and increases as energy rises. We therefore conservatively adopt its low-energy value across the entire energy range. This choice over-estimates the suppression of this transition at high energies, thereby weakening the bound obtained.

By invoking Eq.~\eqref{Eq:Geochem_ceiling_bound}, a constraint can be placed on the operator in Eq.~\eqref{Eq:Beta_op}. We again express this constraint in terms of the cross section proxy $m^2_{\chi} / 4\pi \Lambda_{\rm eff}^4$. This is shown by the dashed green curve in Fig.~\ref{fig:Main_plot} for the standard $V-A$ operator, with projections for the remaining operators given in Appendices~\ref{Sec:Appendix_chiral} and \ref{Sec:Appendix_lorentz}.

\subsection{Discussion}

We find that our geochemical projection is comparable to the existing radiochemical bounds~\cite{Ishidoshiro:2026xga}, cutting through the centre of the SN1987A constraint. While the projection is weaker than the XENON1T and Super-K projections~\cite{Dror:2019dib}, importantly, the lower kinematic threshold of the geochemical method allows the geochemical ceiling to extend to lower DM masses. 

Our supernova bound (blue) and geochemical ceiling (green) provide complementary probes of CC DM absorption, covering a large region of parameter space. Notably, the geochemical projection extends into the region that is not subject to supernova bounds. This is particularly important below a DM mass of approximately $0.3~\rm{MeV}$, where no current constraints apply.

A discontinuity in our geochemical projection occurs at $m_{\chi} \approx 2.8 ~\rm MeV$, where the allowed transition becomes kinematically accessible. The lower-mass limit is determined by the $^{205}$Tl to $^{205}$Pb nuclear transition energy threshold, below which the DM cannot induce any nuclear transitions. The curve rises with increasing $m_{\chi}$ because the DM number density, and hence its flux, decreases as the DM mass increases.

These results should be regarded as sensitivity projections, because LOREX is yet to take any data. Despite having pure samples, extracting and counting the small number of $^{205}$Pb atoms within the much larger sample remains challenging~\cite{E121:2024zpp}. Nevertheless, our work highlights the potential applications of LOREX as a DM probe, beyond its original goal of measuring the solar $pp$ neutrino flux. 

\section{Conclusion}
\label{Sec:Conclusion}
We have derived world-leading constraints on DM-induced charged-current fermionic absorption using SN1987A. In contrast with existing constraints on this process, our result is far more general. It applies to any new particle that permits charged-current absorption (not just those that make up the DM) and extends to arbitrarily small masses. We have extended this analysis to a comprehensive set of dimension-six operators that permit DM absorption by nucleons. 

We have proposed a novel technique to detect DM-induced beta decay using ancient terrestrial minerals. This new geochemical detection method can be realised by reinterpreting the future solar neutrino experiment LOREX, which aims to measure the solar $pp$ neutrino flux using ancient lorandite samples. The low energy threshold of the  thallium-205 to lead-205 nuclear transition enables this method to be sensitive to small DM masses. Moreover, this geochemical method would constrain large cross sections that are inaccessible to SN techniques due to trapping effects. This highlights the potential of geochemical searches as a novel DM detection method for light DM, complementary to supernova bounds.

\section*{Acknowledgements}
This work was supported in part by the ARC Centre of Excellence for Dark Matter Particle Physics, CE200100008. M.B.G.V. was supported by a University of Melbourne Research Scholarship.

\bibliographystyle{apsrev4-1}
\bibliography{ref}

\appendix
\section{Chiral Operator Basis}
\label{Sec:Appendix_chiral}

\begin{figure*}[t]
    \centering

    \subfloat[Scalar\label{fig:chiral_scalar}]{%
        \includegraphics[width=0.48\textwidth]
        {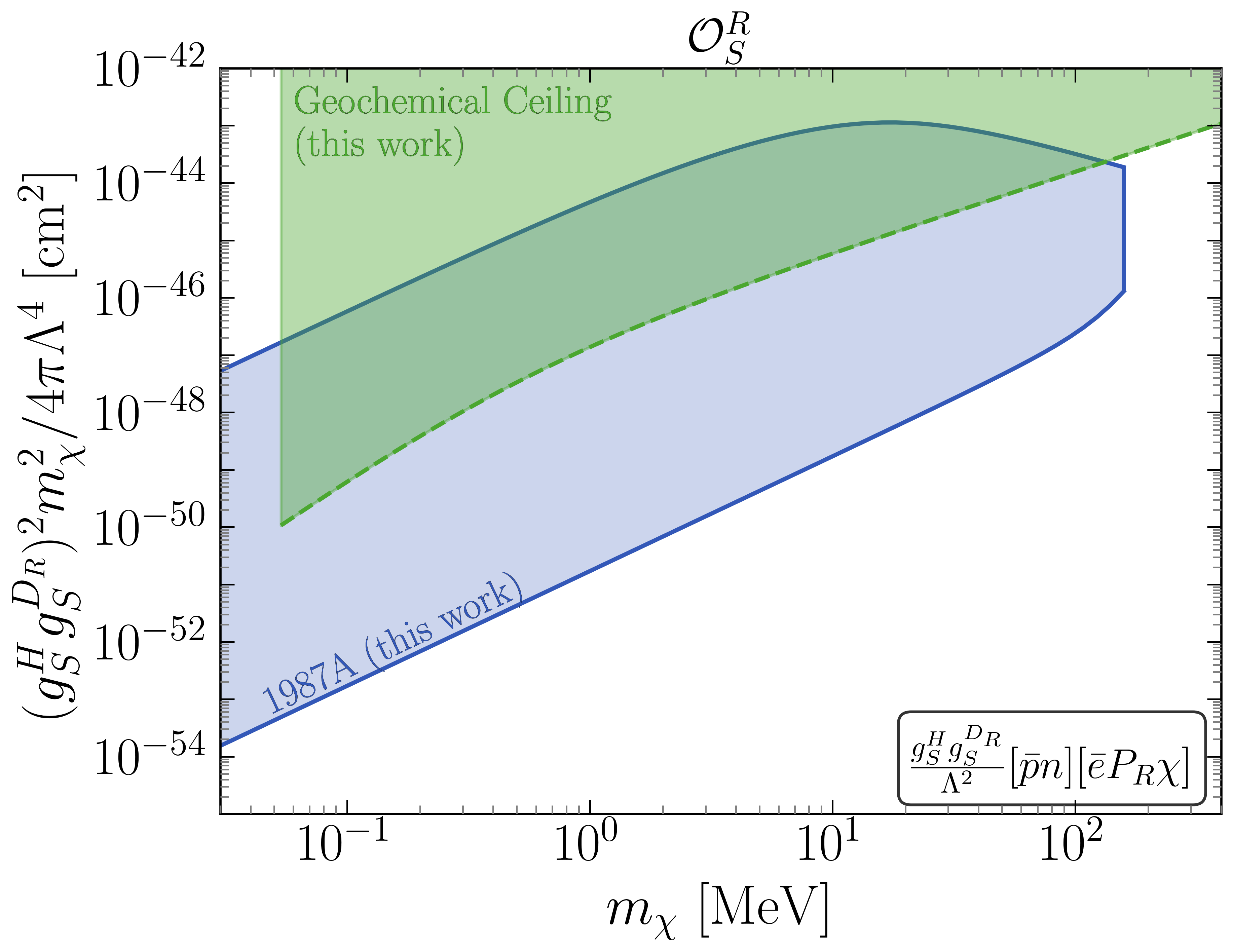}
    }
    \hfill
    \subfloat[Pseudoscalar\label{fig:chiral_pseudoscalar}]{%
        \includegraphics[width=0.48\textwidth]
        {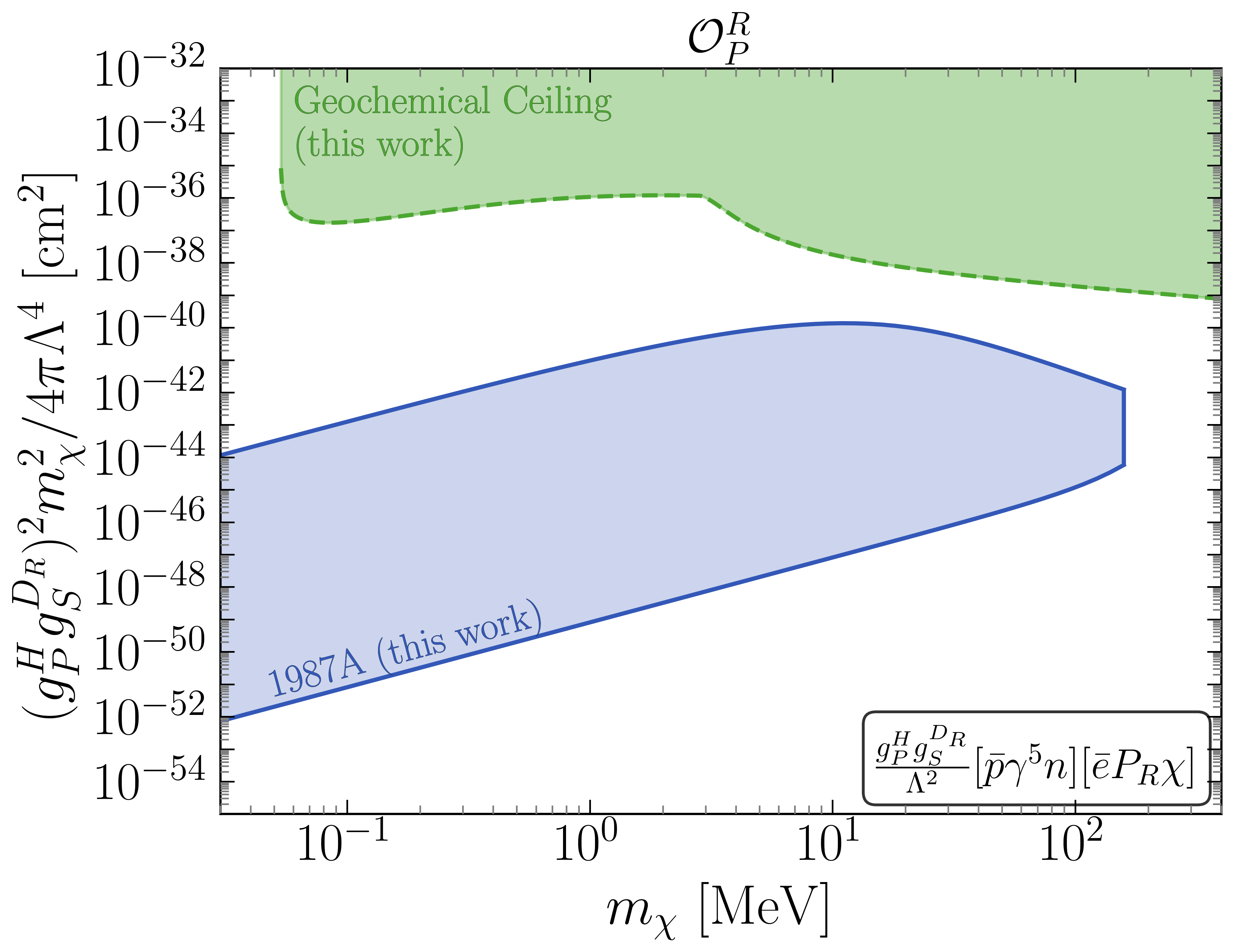}
    }

    \par\vspace{0.1cm}

    \subfloat[Vector\label{fig:chiral_vector}]{%
        \includegraphics[width=0.48\textwidth]
        {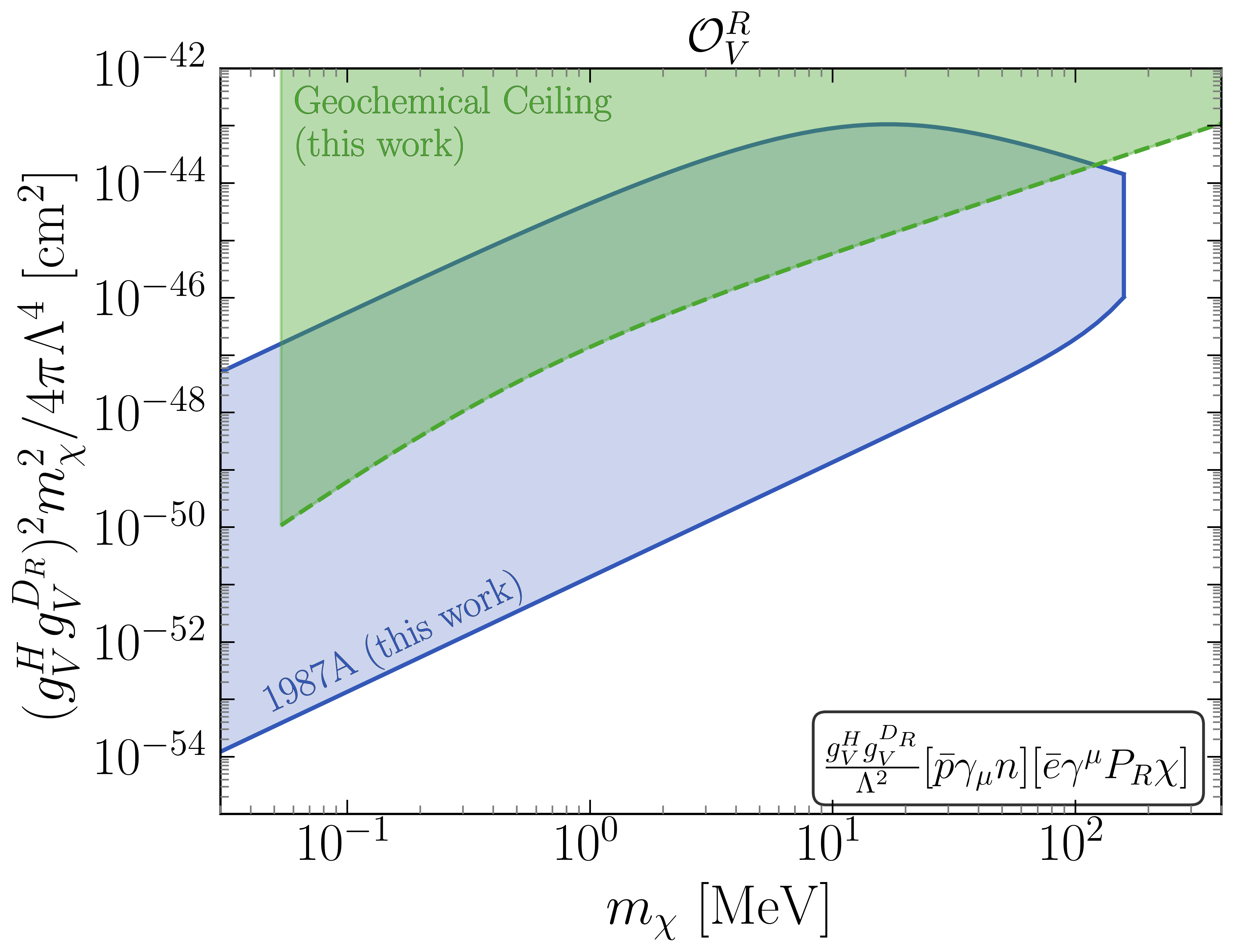}
    }
    \hfill
    \subfloat[Axial\label{fig:chiral_axial}]{%
        \includegraphics[width=0.48\textwidth]
        {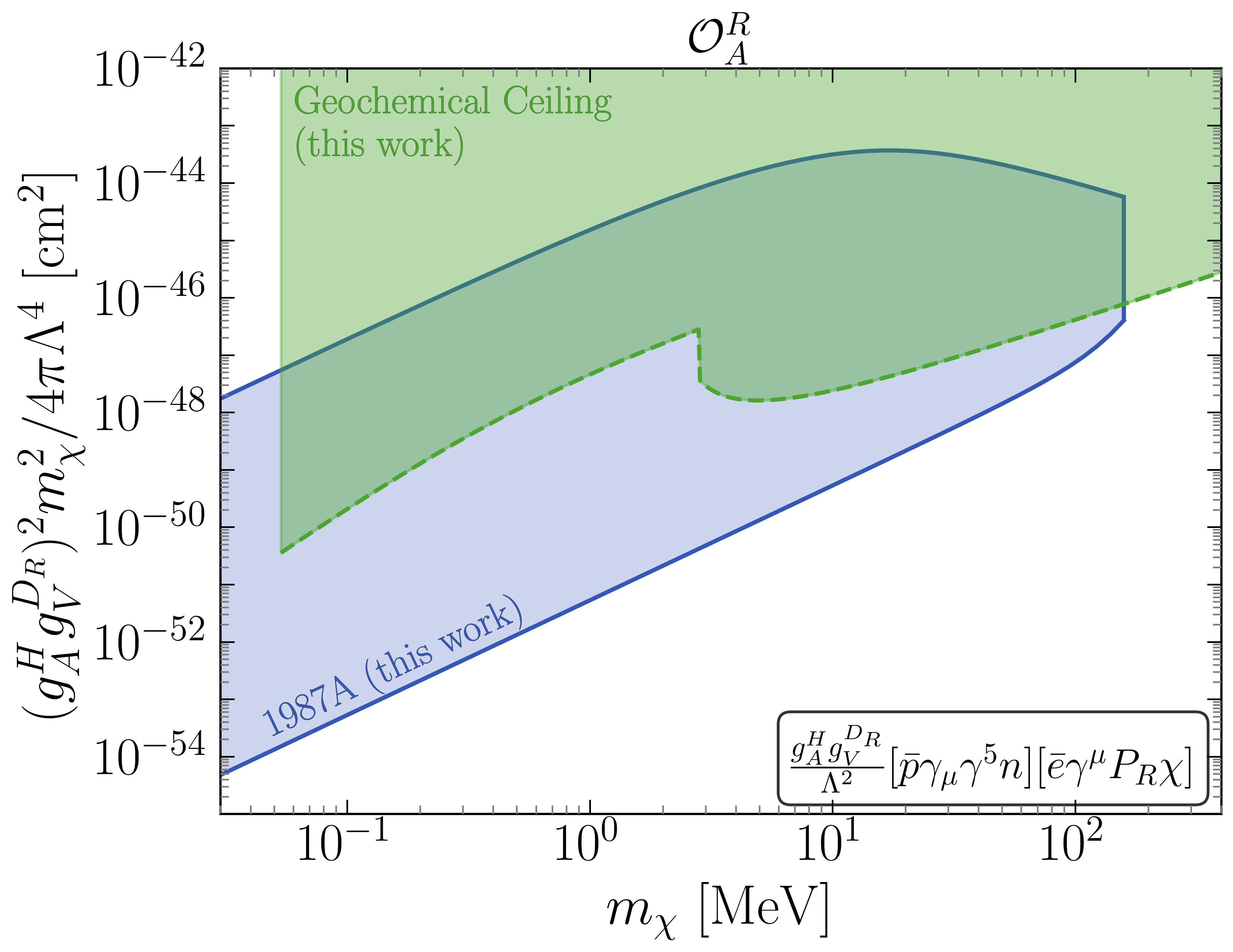}
    }

    \caption{Astrophysical bounds and geochemical projections for the chiral operators of Eqs.~\eqref{Eq:Scalar_R_Op}--\eqref{Eq:Axial_R_Op}.}
    \label{fig:chiral_ops}
\end{figure*}

In Fig.~\ref{fig:chiral_ops}, we show our supernova constraints and geochemical projections for the operators defined in Eqs.~\eqref{Eq:Scalar_R_Op}--\eqref{Eq:Axial_R_Op}. The bounds on the remaining $P_L$ operators are identical and are therefore not shown. 

The Gamow–Teller (GT) transition is included for the pseudoscalar and axial-vector operators, giving rise to the feature at $m_\chi \approx 2.8~\rm MeV$. It is absent for the scalar and vector operators, as these do not induce spin-dependent nuclear transitions.

Since $M_{Tl} \gg m_{\chi}$, the squared matrix element for the geochemical process is approximately independent of $m_{\chi}$. Consequently, the resulting projections weaken with increasing $m_{\chi}$ only due to the decreasing DM flux. This behaviour differs for the pseudoscalar operator as it is momentum-suppressed. In this case, the squared matrix element is proportional to the small recoil energy of the lead nucleus,
which depends on $m_\chi$.

\section{General Operator Basis}
\label{Sec:Appendix_lorentz}

\begin{figure*}[t]
    \centering

    \subfloat[Scalar-Scalar\label{fig:scalar_scalar}]{%
        \includegraphics[width=0.48\textwidth]
        {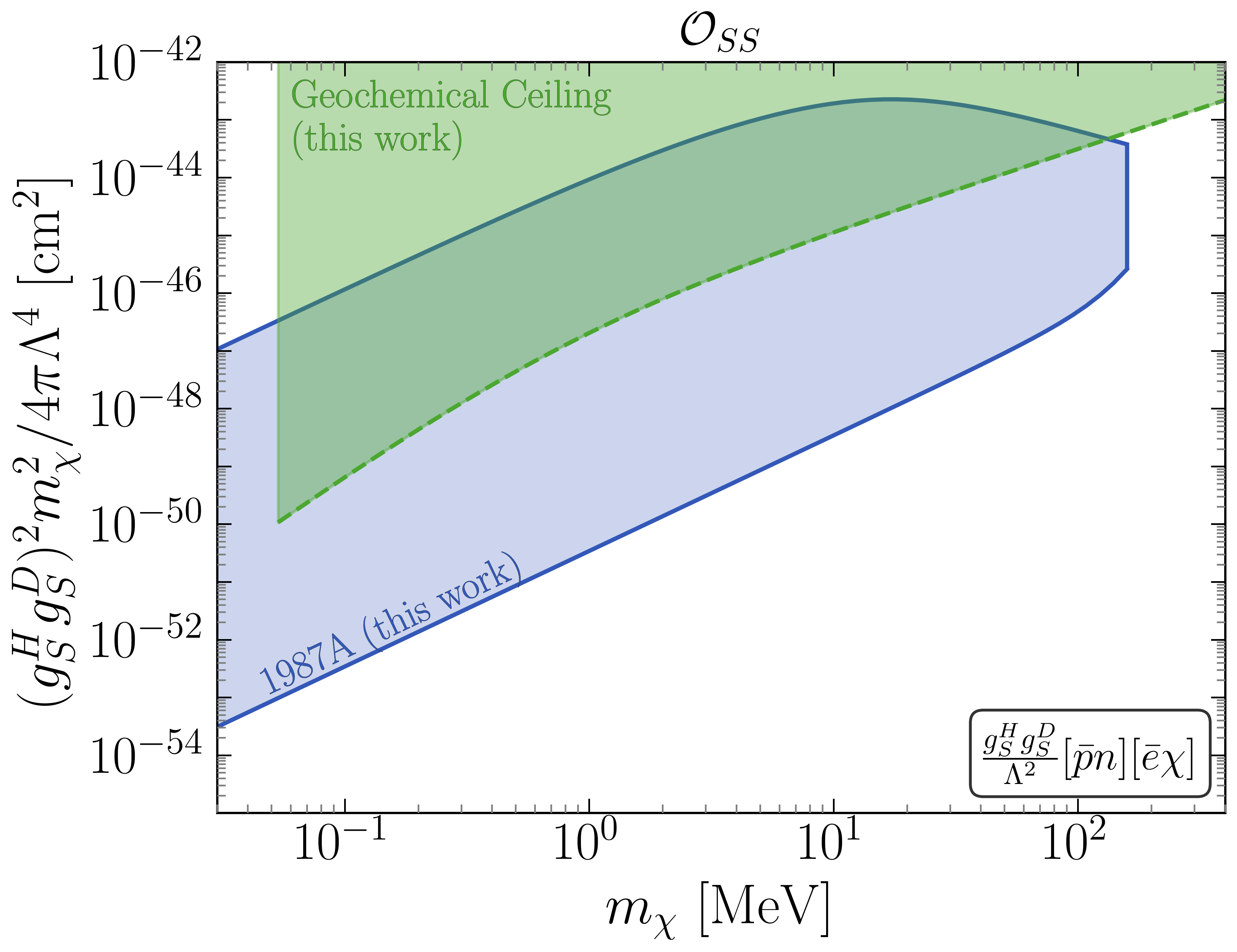}
    }
    \hfill
    \subfloat[Scalar-Pseudoscalar\label{fig:scalar_pseudoscalar}]{%
        \includegraphics[width=0.48\textwidth]
        {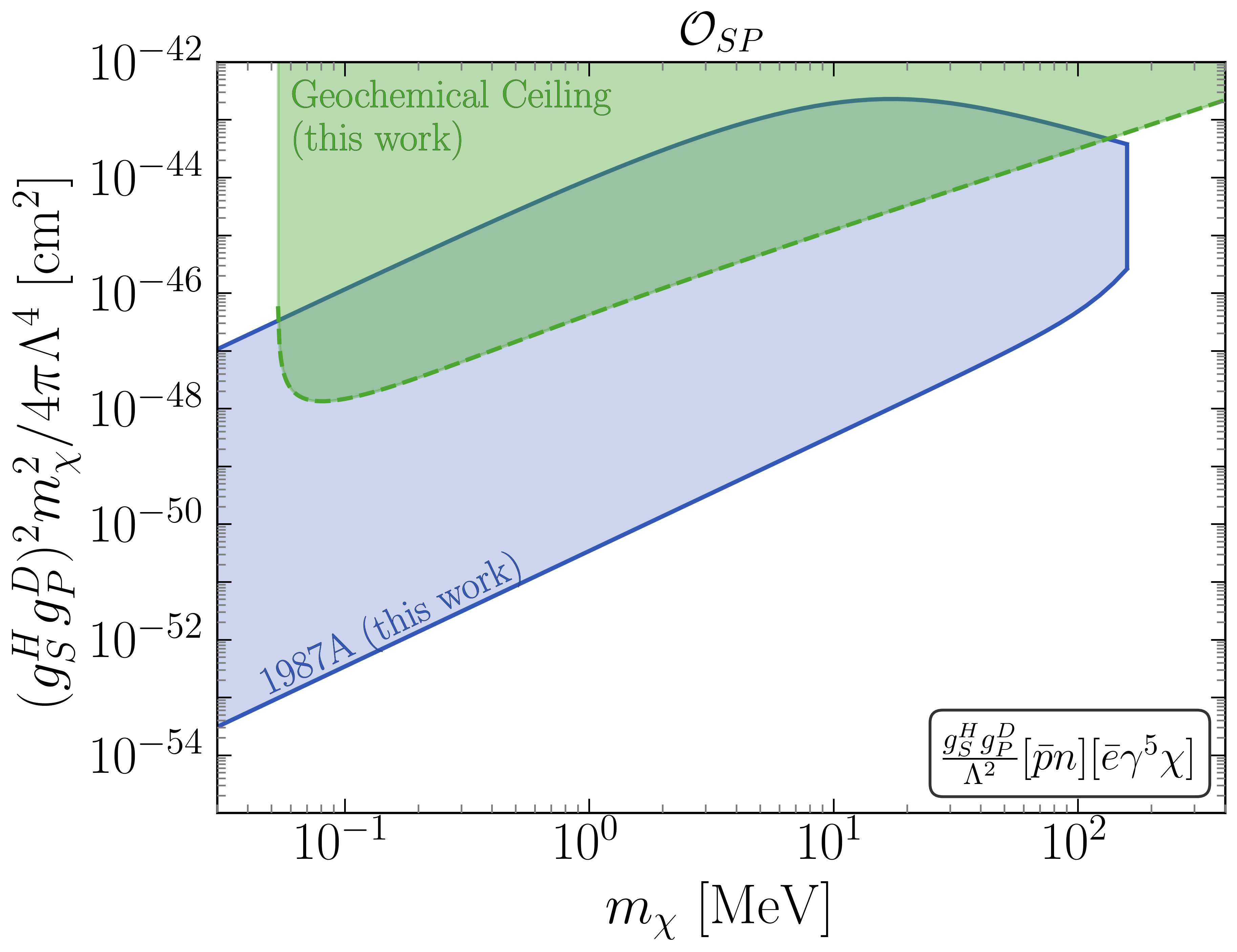}
    }

    \par\vspace{0.1cm}

    \subfloat[Pseudoscalar-Scalar\label{fig:pseudoscalar_scalar}]{%
        \includegraphics[width=0.48\textwidth]
        {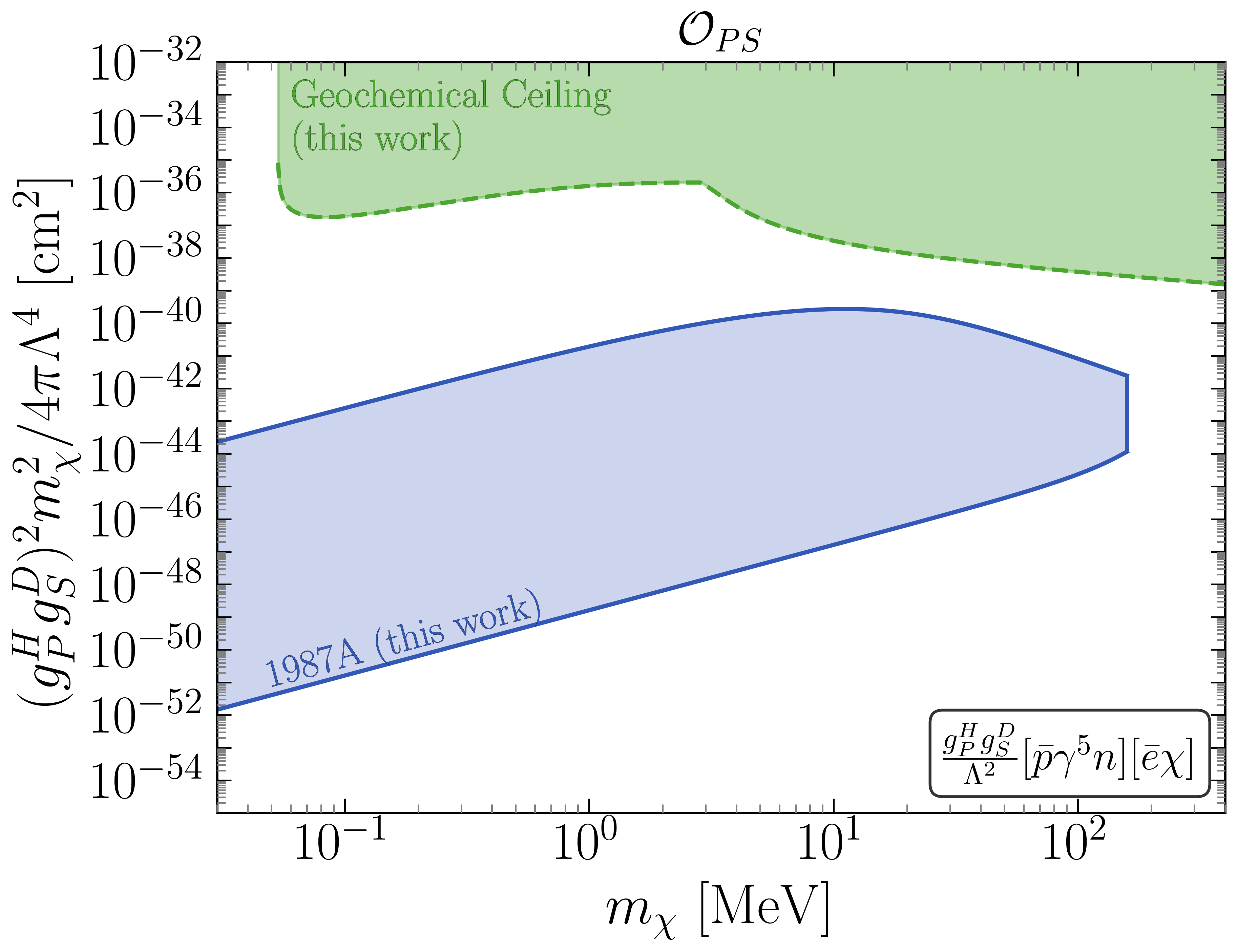}
    }
    \hfill
    \subfloat[Pseudoscalar-Pseudoscalar\label{fig:pseudoscalar_pseudoscalar}]{%
        \includegraphics[width=0.48\textwidth]
        {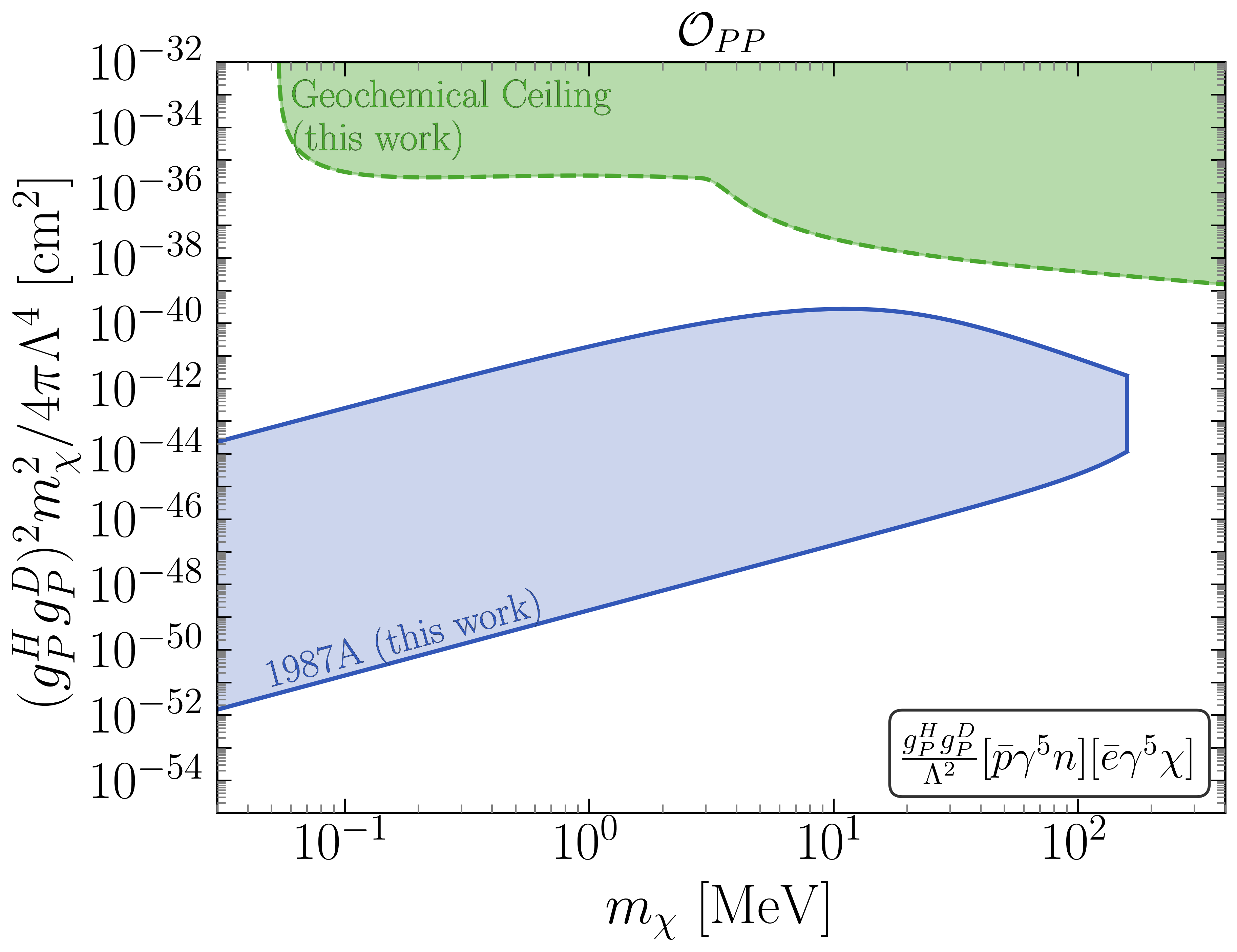}
    }

    \caption{Astrophysical bounds and geochemical projections for the four-fermion operators of Eqs.~\eqref{Eq:Scalar_Scalar}--\eqref{Eq:Pseudo_Pseudo}.}
    \label{fig:norm_ops_scalar}
\end{figure*}

\begin{figure*}[t]
    \centering

    \subfloat[Vector-Vector]{%
        \includegraphics[width=0.48\textwidth]
        {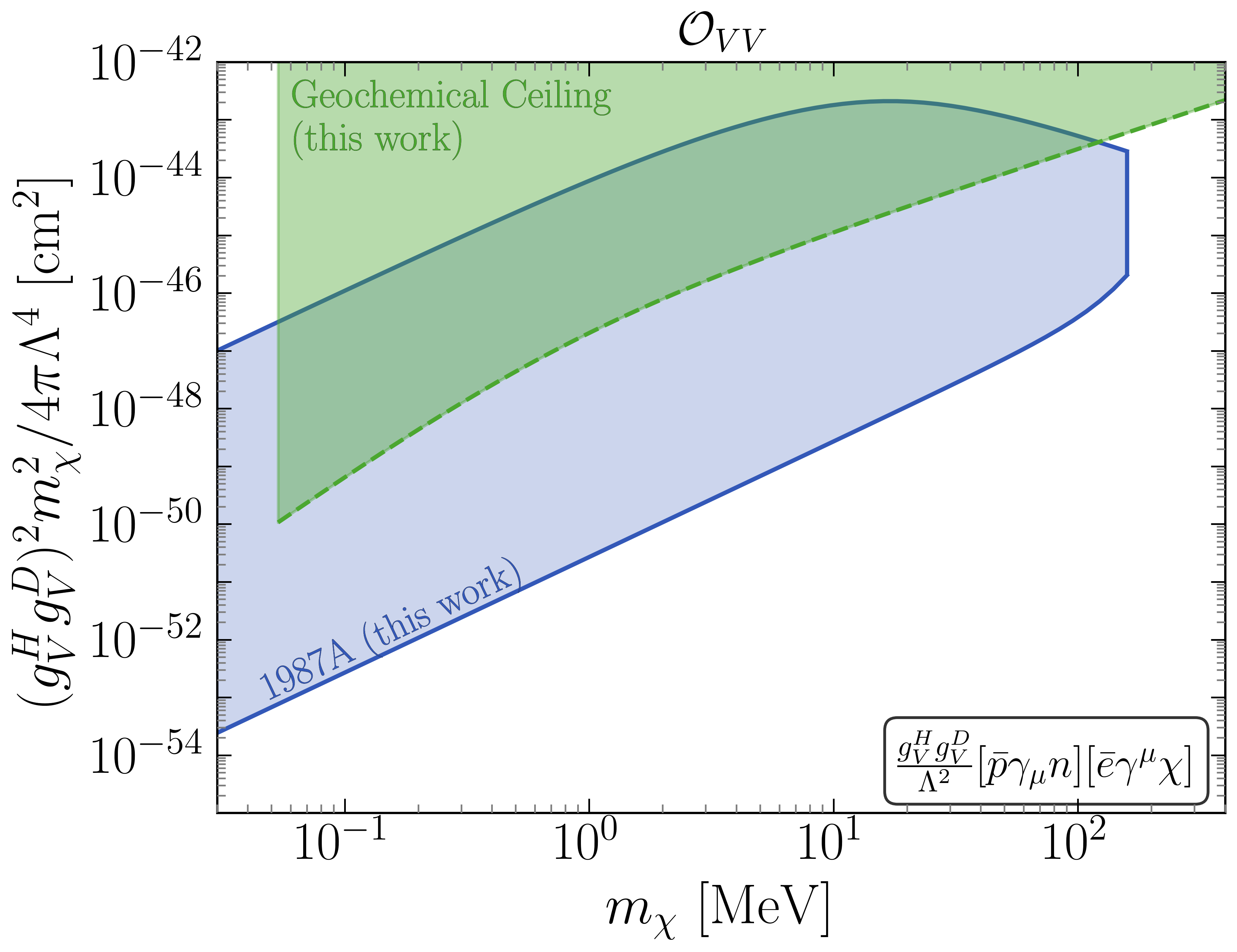}
    }
    \hfill
    \subfloat[Vector-Axial]{%
        \includegraphics[width=0.48\textwidth]
        {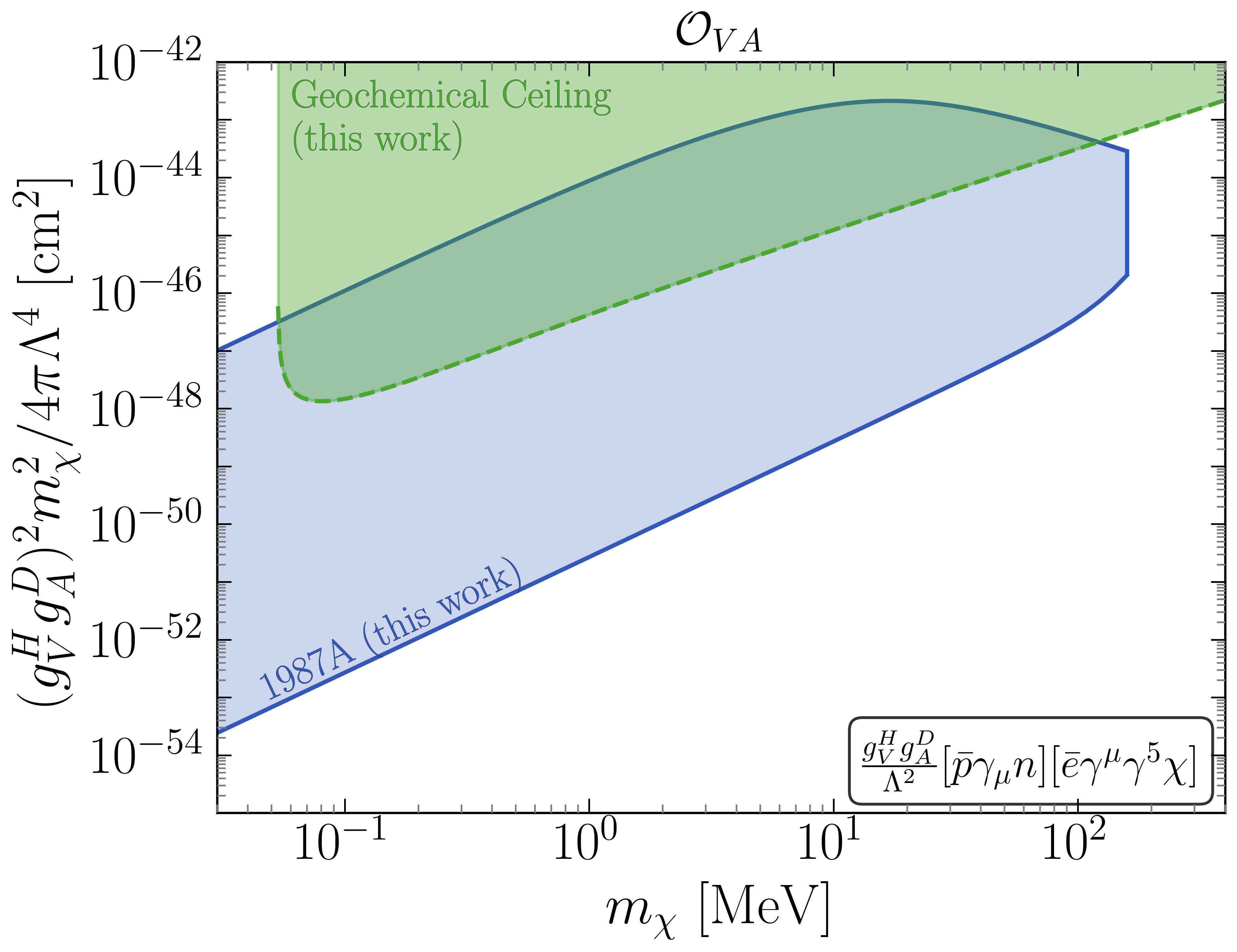}
    }

    \par\vspace{0.1cm}

    \subfloat[Axial-Vector]{%
        \includegraphics[width=0.48\textwidth]
        {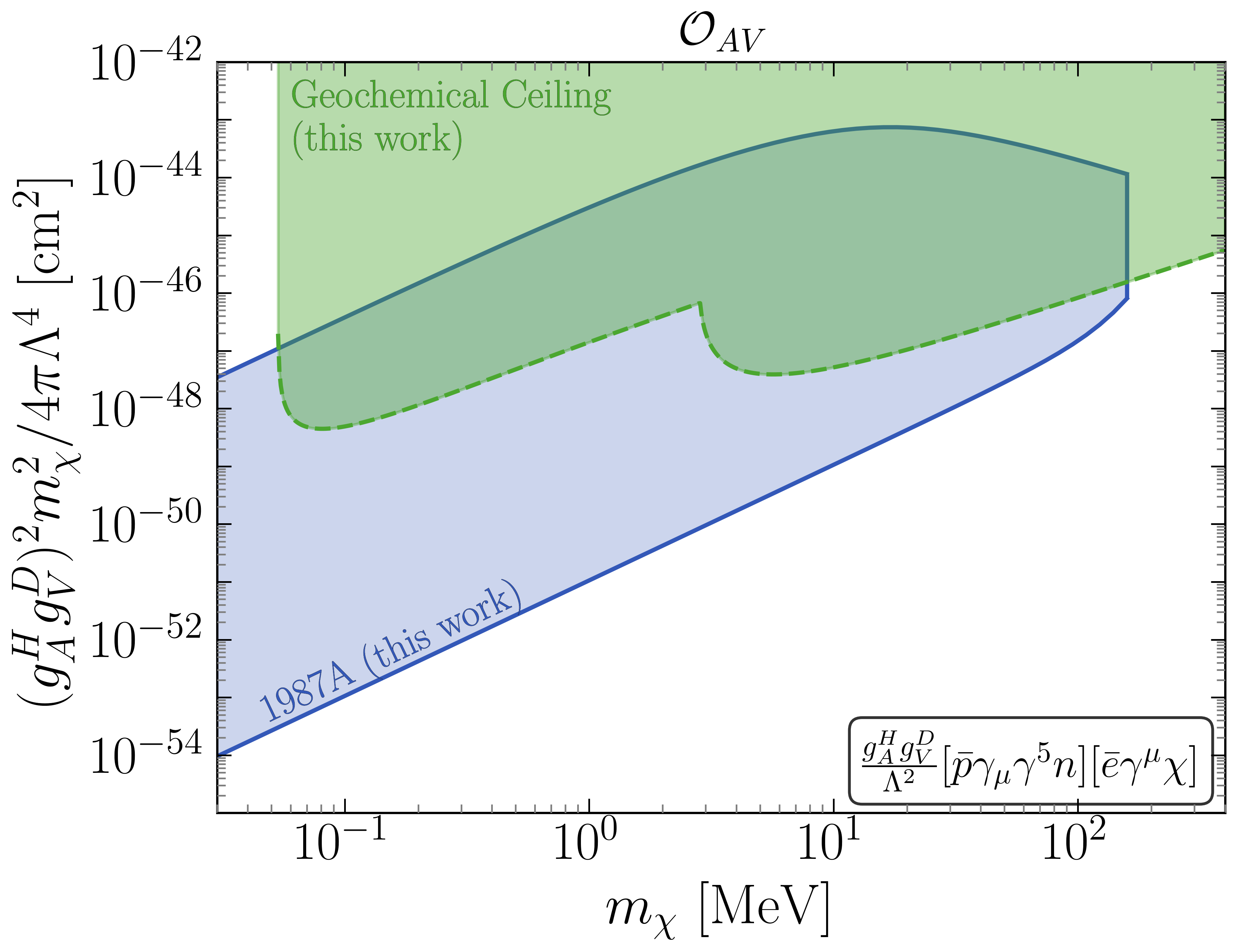}
    }
    \hfill
    \subfloat[Axial-Axial]{%
        \includegraphics[width=0.48\textwidth]
        {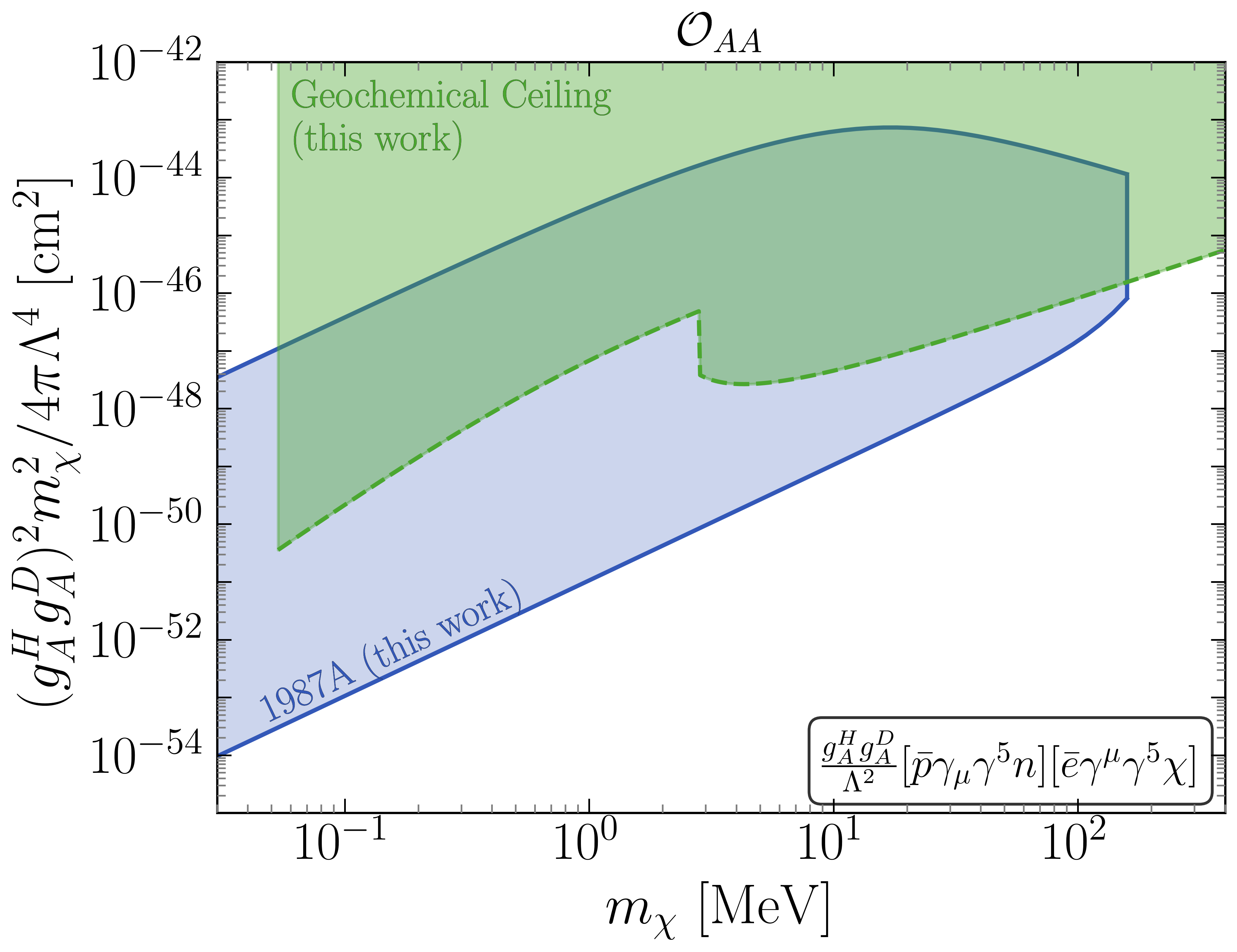}
    }

    \caption{Astrophysical bounds and geochemical projections for the four-fermion operators of Eqs.~\eqref{Eq:Vector_Vector}--\eqref{Eq:Axial_Axial}.}
    \label{fig:norm_ops_vector}
\end{figure*}

We now consider the bounds on the following eight operators,
\begin{gather}
    \mathcal{O}_{SS} = \big[\bar{p} n\big] \big[\bar{e}  \chi \big] \, , \label{Eq:Scalar_Scalar} \\
    \mathcal{O}_{SP} = \big[\bar{p} n\big] \big[\bar{e} \gamma^5 \chi \big] \, , \\
    \mathcal{O}_{PS} =\big[\bar{p} \gamma^5 n\big] \big[\bar{e} \chi \big] \, , \\
    \mathcal{O}_{PP} =\big[\bar{p} \gamma^5 n\big] \big[\bar{e} \gamma^5 \chi \big] \, , \label{Eq:Pseudo_Pseudo} \\
    \mathcal{O}_{VV} = \big[\bar{p} \gamma_{\mu} n\big] \big[\bar{e} \gamma^{\mu} \chi \big] \, , \label{Eq:Vector_Vector}\\
    \mathcal{O}_{VA} = \big[\bar{p} \gamma_{\mu} n\big] \big[\bar{e} \gamma^{\mu} \gamma^5 \chi \big] \, ,\\
    \mathcal{O}_{AV} = \big[\bar{p} \gamma_{\mu} \gamma^{5} n \big] \big[\bar{e} \gamma^{\mu} \chi \big]\, , \\
    \mathcal{O}_{AA} = \big[\bar{p} \gamma_{\mu} \gamma^{5} n \big] \big[\bar{e} \gamma^{\mu} \gamma^5 \chi \big]\, . \label{Eq:Axial_Axial}
\end{gather}
The corresponding constraints and projections are shown in Figs.~\ref{fig:norm_ops_scalar} and~\ref{fig:norm_ops_vector}. The Gamow-Teller transition at $m_{\chi} \approx 2.8~\rm MeV$ is only included when the hadronic bilinear is either pseudoscalar or axial. The distinctive shape of the pseudoscalar geochemical projections arises from the momentum suppression discussed in Appendix~\ref{Sec:Appendix_chiral}.

\end{document}